\documentclass{vgtc}                          

\graphicspath{{figures/}{pictures/}{images/}{./}} 

\usepackage{times}     

\usepackage{tabu}                      
\usepackage{booktabs}                  
\usepackage{lipsum}                    
\usepackage{mwe}                       

\usepackage{mathptmx}                  

\onlineid{0}

\vgtccategory{Research}

\vgtcinsertpkg

\title{\textit{CalmAR}: Principles for Calm and Intelligent Everyday AR Experiences}

\author{Francielly Rodrigues\thanks{e-mail: francielly@vt.edu}\\ %
\and Meaghan Dee\thanks{e-mail: meaghand@vt.edu}\\ %
\and Todd Ogle\thanks{e-mail: jogle@vt.edu}\\ %
\and Mason Szczesniak\thanks{e-mail: masonsez@vt.edu}\\ %
\and Leo Robbins\thanks{e-mail: robbinsl667@vt.edu}\\ %
\and Doug A. Bowman\thanks{e-mail: dbowman@vt.edu}}
\affiliation{\scriptsize Virginia Tech}

\abstract{
As augmented reality (AR) systems grow increasingly intelligent, context-aware, and pervasive, there is a critical need for careful design that ensures these technologies enhance users' lives without becoming intrusive, overwhelming, or dangerous. In this work, we explore the design space of \textit{CalmAR} interfaces, which aim to promote mental well-being and a balanced life by remaining unobtrusive, non-distracting, non-overwhelming, and safe, while still supporting utility, productivity, and effectiveness. Drawing on prior literature on calm technology and context-aware AR, we contribute a preliminary set of design principles for \textit{CalmAR} interfaces, illustrated through a series of 360-degree video prototypes. 
} 


\begin{document}



\maketitle

\section{Introduction} 

It is widely believed that wearable augmented reality (AR) smart glasses will be the next paradigm of personal computing \cite{grubert2016towards}. Meta’s recent Project Orion and Ray-Ban Display glasses \cite{meta2024orion, meta2025rayban}, alongside Google’s Android XR glasses developed in partnership with Samsung \cite{google2026eyewear}, are one vision of this future, delivering AR glasses platforms in lightweight form factors with high-quality displays. It is envisioned that many people may wear such glasses all day every day (not just for work) and that they will become as indispensable as smartphones are today.

AR smart glasses are so enticing because they offer immediate and ubiquitous access to information. Unlike smartphones, the display is visible all the time, and unlike smart watches, it can be large and contain a great deal of information. Since AR tracks the user’s head, the effective display space is infinite---the entire world becomes a canvas. This allows a virtual calendar to hang above your desk, a navigation route to display on the road in front of you, and a to-do list to sit in the palm of your hand.

But this great potential also comes with many possible pitfalls. It will be tempting for users to cram as much information as they can into the real world, which could lead to information overload, lack of focus on primary tasks, and distraction from real-world tasks or people. In some cases, AR information might even be dangerous (e.g., Pokemon Go users walking out into traffic while staring at the map on their phones \cite{wagner2017pokemon}.)

For these reasons, AR smart glasses need to be smarter about what information they present, and when/where/how that information is presented. By sensing and/or inferring the context of use, these systems could make context-aware, adaptive decisions about what is displayed \cite{lindlbauer2019context, cheng2021semanticadapt}. For example, we recently demonstrated an AR system that used its built-in camera and microphone to detect when the user was having a conversation with someone. It then intelligently dimmed the virtual information being displayed and moved it out of the way of the interlocutor’s face. But if it detected a conversation topic relevant to a piece of virtual information (e.g., the weather), that information was highlighted and placed next to the interlocutor’s face for easy reference \cite{davari2022validating}.

This context-aware, adaptive AR (which we call intelligent AR, or iAR for short) has the potential to provide the right information, at the right time, at the right place, and in the right way without requiring much (if any) explicit interaction by the user. But this sort of intelligence could also be used in annoying or nefarious ways. Context awareness could be used to serve ads to us all day (On the cleaning aisle? Here’s a commercial for that new detergent!), to emphasize social media over real-world interactions, or to make work and other tasks seem more urgent.

Thus, we see a critical need for careful design of future iAR systems. The principles of ``calm technology'' \cite{weiser1996designing} provide a framework for this design. In this work, we explore the design space of \textit{CalmAR}, which we define as \textbf{intelligent AR interfaces designed using calm technology principles}. \textit{CalmAR} interfaces are intended to promote mental well-being and a balanced life, by being unobtrusive, not distracting, not overwhelming, and not dangerous, while still providing utility to users in the form of enhanced productivity and decision-making effectiveness. While we want to promote the typical user experience components of usefulness and usability, we also focus on the emotional impact of the experience.

Our central contribution is a set of preliminary design principles for designing \textit{CalmAR} interfaces, derived from prior literature and refined through iterative prototyping at varying levels of fidelity, culminating in a set of 360-degree videos that illustrate our vision for future \textit{CalmAR}. The principles and prototypes are intended to spark conversation about what people want their future smart glasses experience to be like.

\vspace{-0.1cm}
\section{Exploring the design space of \textit{CalmAR}}

Our work explores the design space of \textit{CalmAR} through three primary categories of activities: 1) background research, 2) ideation, design, and prototyping, and 3) dissemination. In surveying prior work, we identified two main themes that frame our research: 1) calm versus non-calm technology, and 2) advances in consumer, context-aware and intelligent XR.

The first theme concerns calmness and non-calmness in technology.  Weiser and Brown \cite{weiser1996designing} proposed a series of principles for calm technology: a) The user’s attention to the technology must reside mainly in the periphery, b) The technology increases a user's use of his or her periphery, reducing information overload, and c) The technology relays a sense of familiarity to the user and allows awareness of the user's surroundings. Beyond the academic literature, many artists, filmmakers, designers, and companies have developed visions of what a future with AR glasses might look like. These range from Corning’s hopeful ``Day Made of Glass'' video series \cite{corning2011day} to creations that directly conflict with this idea of calmness, such as Matsuda's dystopian ``Hyper Reality'' video \cite{matsuda2016hyper}.

The second theme draws on growing literature spanning consumer, context-aware, and intelligent AR. Grubert’s Pervasive AR vision \cite{grubert2016towards} informs much of our current thinking on how AR technologies can be embedded into many real-world contexts, for use by real people for a variety of purposes. Other work has explored several ways that AR systems can sense the context, infer user needs, and adapt  accordingly \cite{lindlbauer2019context, cheng2021semanticadapt}. Our prior work has demonstrated the benefits of context-aware AR \cite{davari2022validating}, considered the wide range of data that could be used to infer context \cite{davari2024towards}, and prototyped small-scale iAR systems \cite{bowman2022buildar, ilo2024goldilocks}. In line with calm technology principles, Lu et al. explored how AR information could reside in the periphery until the user attends to it or activates it \cite{lu2020glanceable, lu2021evaluating, lu2021exploration, lu2023wild}. 

This exploration led us to formulate an initial set of guiding principles for \textit{CalmAR} interfaces. The principles were then presented to students in an advanced visual communication design class and informed the development of a series of design artifacts, including interviewing, survey development, affinity diagramming, persona development, user journey mapping, mood board development, paper prototyping, aesthetic exploration, consideration of typography, color, and icon usage, and exploration of Google Material Design and iOS Human Interface guidelines. These artifacts served to explore, question, and discuss the validity of each principle.

Next, informed by the outcomes of the class, we collaborated through multiple rounds of brainstorming and development focused on identifying scenarios to illustrate our principles, which resulted in a set of 360-degree video prototypes\footnote{Available at: \url{https://www.youtube.com/watch?v=5IJltCl9Hpc}} that provided a realistic first-person experience that can be viewed in a VR headset. We used a 360-degree camera rig to capture first-person video in a variety of real-world settings, including an apartment, a library, a bus, and a walking path. To mitigate possible VR sickness issues, we were careful to avoid rotations of the camera and only used very slow walking speeds. To integrate the brainstormed augmentations into the recorded videos, we implemented UI elements inspired by the course design activities.

\vspace{-0.1cm}
\section{\textit{CalmAR} Principles} \label{sec:3}

Throughout the design space exploration, we refined and iteratively adapted the \textit{CalmAR} principles. In this section, we present the current version of the principles, organized into four categories. Although preliminary and not formally validated, we believe these principles offer useful guidance for designers sharing our vision of future \textit{CalmAR} systems. Alongside each principle, we share examples from our 360-degree video prototypes to illustrate how it can be applied. Note that yellow elements (text, highlights, gaze indicators, and sound icons) are illustrative overlays and do not appear in the original \textit{CalmAR} interface.


\subsection{Use the display in unobtrusive ways}

To prevent cognitive overload and occlusion of the real world, an AR interface should maintain a minimal visual presence during routine use. In practice, this translates to two principles: avoid using the display unless necessary, and when its use is required, present information in non-obtrusive ways.

\subsubsection{Minimize display usage by default} 

\begin{figure}
    \centering
    \includegraphics[width=0.93\linewidth]{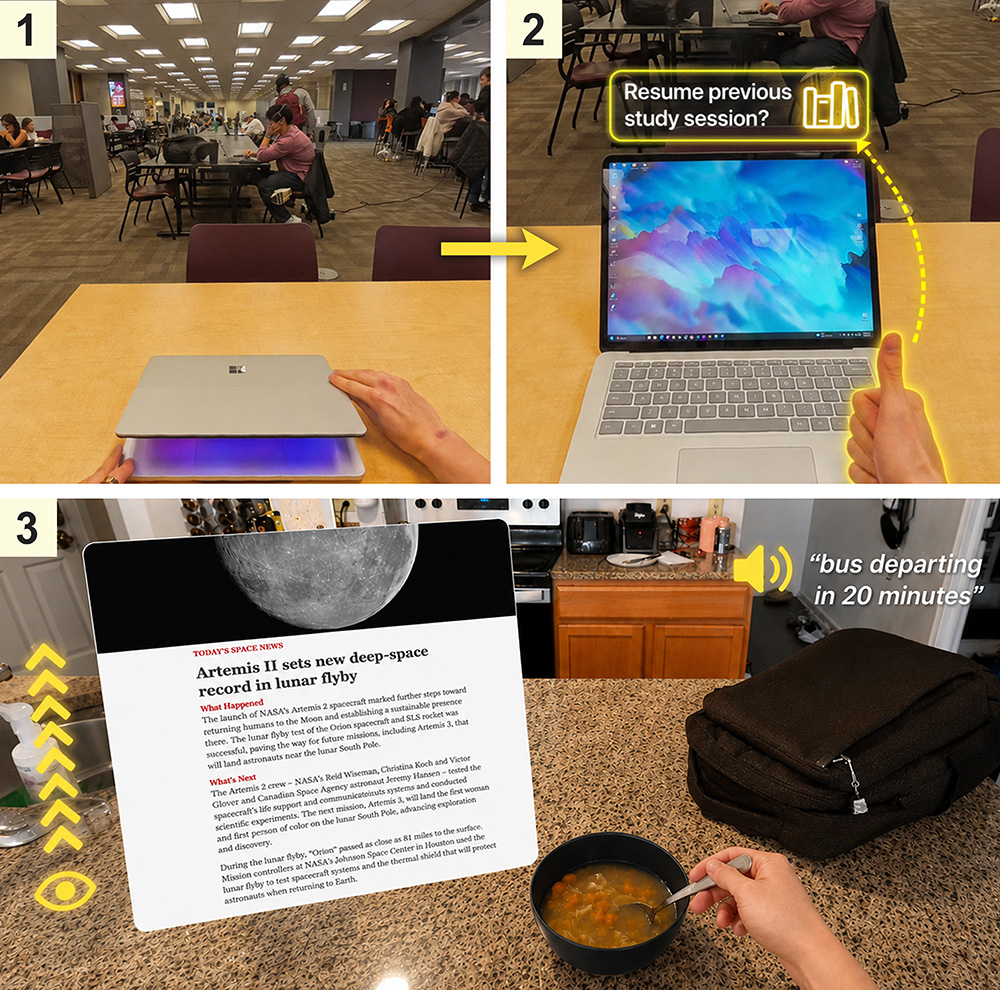}
    \caption{(1) Visual information is hidden by default, appearing only when contextually relevant as (2) the user opens their laptop. (3) Audio notifications are leveraged to deliver information, keeping visual elements off the screen.}
    \label{fig:p1}
    \vspace{-0.4cm}
\end{figure}

The default state of the AR visual display should be (nearly) blank, presenting visual information only when explicitly triggered or contextually necessary. This is demonstrated in Figure \ref{fig:p1}-1, where the interface remains completely clear until the system determines there is relevant content to display. In addition, the system should provide an effortless content dismissal mechanism, such as a dedicated physical button (e.g., Magic Leap's ``reality'' button), to instantly deactivate all virtual layers and return the user to unmodified reality. Furthermore, multimodal information delivery, such as leveraging audio and haptic outputs, can keep visual data off the screen, as illustrated by the audio system prompt in Figure \ref{fig:p1}-3.

\subsubsection{Use unobtrusive presentation methods when the visual display must be used}

\begin{figure}[h]
    \centering
    \includegraphics[width=0.95\linewidth]{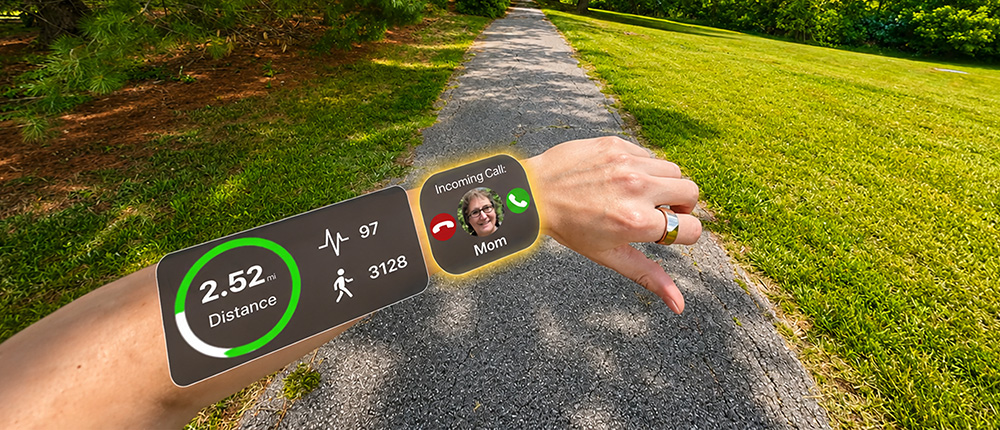}
    \caption{Relevant information and notifications are anchored to the user's wrist, remaining unobtrusive and out of view until needed.}
    \label{fig:p2}
    \vspace{-0.3cm}
\end{figure}

Unobtrusive visual display allows the user to maintain presence in and awareness of the physical world, and keeps virtual information from demanding attention constantly. This principle has several implications. When information requires a visual presence, it should occupy the user's periphery unless it requires attention urgently or represents the user's primary task. Position visual elements outside the user's direct line of sight to allow them to maintain awareness of their physical surroundings. Structure virtual content so that it can be instantly understood at a glance, minimizing the time the user spends processing the interface. This is depicted in Figure \ref{fig:p2}, where relevant information is attached to the user's wrist and remains out of view until the user intentionally brings it into sight.

Use attention-grabbing elements, such as animation or high-contrast color shifts, sparingly and only for critical updates. Keep system notifications as subtle and non-intrusive as possible to prevent abrupt visual interruption and cognitive distraction. In Figure \ref{fig:p2}, this is depicted through a non-obtrusive notification for a relevant incoming call appearing on the user's wrist.

\begin{figure}[h!]
    \centering
    \includegraphics[width=0.95\linewidth]{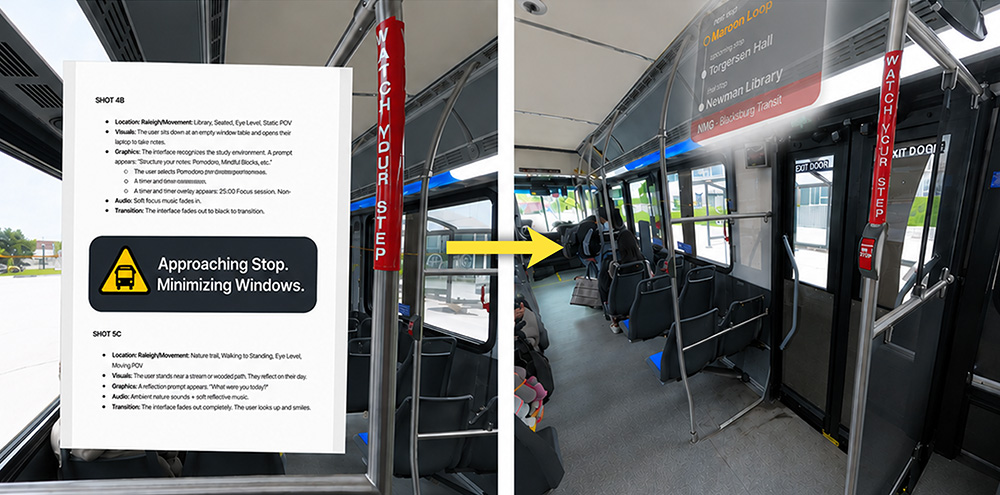}
    \caption{Upon detecting context (bus stop approaching), the system issues an alert and automatically minimizes all active content to ensure the user has an unobstructed view to depart the bus.}
    \label{fig:p3}
    \vspace{-0.3cm}
\end{figure}

\subsection{Adapt to the context}

The central premise of intelligent AR is that AI models can detect and make inferences about the context, leading to useful adaptations based on contextual information. In this section, we focus on two principles describing how context-aware adaptation can promote calmness specifically.

\vspace{-0.1cm}
\subsubsection{Detect the context to determine appropriate attention allocation}


When users are performing activities in the physical world that require cognitive resources, AR information, even if it's relevant, may divide the user's attention and overwhelm cognitive resources. Thus, \textit{CalmAR} systems should detect the context to determine how much of the user’s attention can and should be allocated to the AR interface. This implies continuous evaluation of the user's environment, task load, and cognitive/affective states to establish an appropriate threshold for information delivery. Then, this contextual assessment can be used to dynamically adjust the density and modality of the virtual content, ensuring the AR system never over-allocates or demands attention during critical real-world tasks. In Figure \ref{fig:p3}, the system recognizes the final bus stop and clears the display so the user can safely exit the bus.

\vspace{-0.1cm}
\subsubsection{Automate content presentation only under high contextual confidence}

\begin{figure}[h!]
    \centering
    \includegraphics[width=0.95\linewidth]{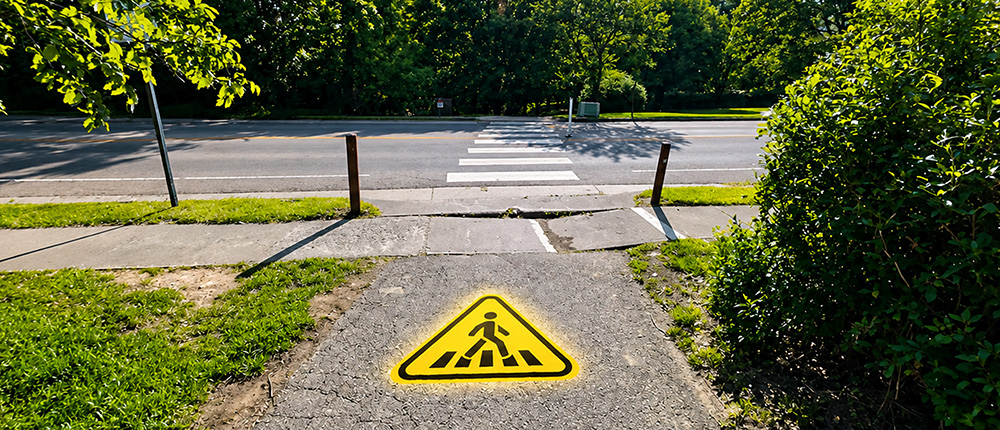}
    \caption{Automatic placement of a crosswalk warning along the user's path based on identified high contextual relevance.}
    \label{fig:p4}
    \vspace{-0.3cm}
\end{figure}

One of the promises of intelligent AR is that systems can determine what content is needed and display it proactively, without users needing to explicitly request or confirm it. However, this automatic placement could have significant negative effects if the prediction is incorrect. Thus, we suggest to only automatically place virtual content if there is high confidence that it is relevant to the current context. Limit proactive system behaviors to instances of high certainty to prevent false positives and interruptions. When confidence is high, position the relevant content seamlessly within the environment; when confidence is low, explore alternative modalities, withhold the information entirely or defer to explicit user invocation. Figure \ref{fig:p4} illustrates this: upon identifying high relevance, the system automatically places a crosswalk warning to ensure user safety.

\subsection{Balance user agency and effort in interaction}

This category addresses a central tradeoff in intelligent AR---the tradeoff between user agency and user effort. We suggest that achieving calmness requires a careful balance, both minimizing the amount of manual interaction and ensuring that the user remains in control.

\subsubsection{Minimize duration and friction of manual interactions}

\begin{figure}[h!]
    \centering
    \includegraphics[width=0.95\linewidth]{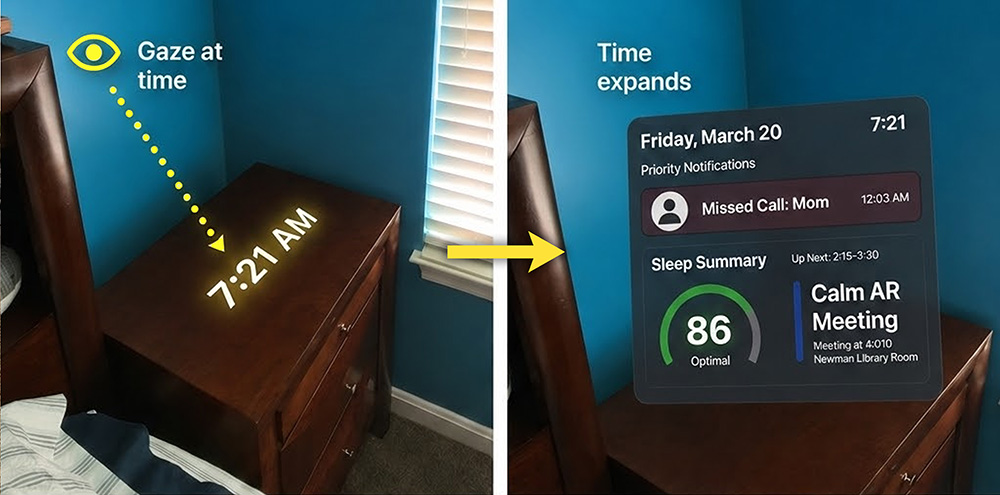}
    \caption{A simple gaze interaction expands the virtual element to reveal relevant information.}
    \label{fig:p5}
    \vspace{-0.3cm}
\end{figure}

While intelligent AR systems can reduce the amount of required manual input by proactively displaying content or adapting the interface, they will never be able to eliminate manual interaction. To maintain calmness, then, systems must ensure that manual interactions are brief and low-friction. Input mechanisms, such as mid-air gestures, voice commands, or physical button presses, should be designed to require minimal physical and cognitive effort. Designers should avoid complex menu hierarchies or prolonged interaction sequences, allowing users to execute tasks rapidly so they can quickly return their focus to the physical world. Figure \ref{fig:p5} illustrates this principle, where a simple glance at an unobtrusive clock on the bedside table expands it to reveal additional information.

\subsubsection{Automatically suggest content upon intent detection}

\begin{figure}[h!]
    \centering
    \includegraphics[width=0.95\linewidth]{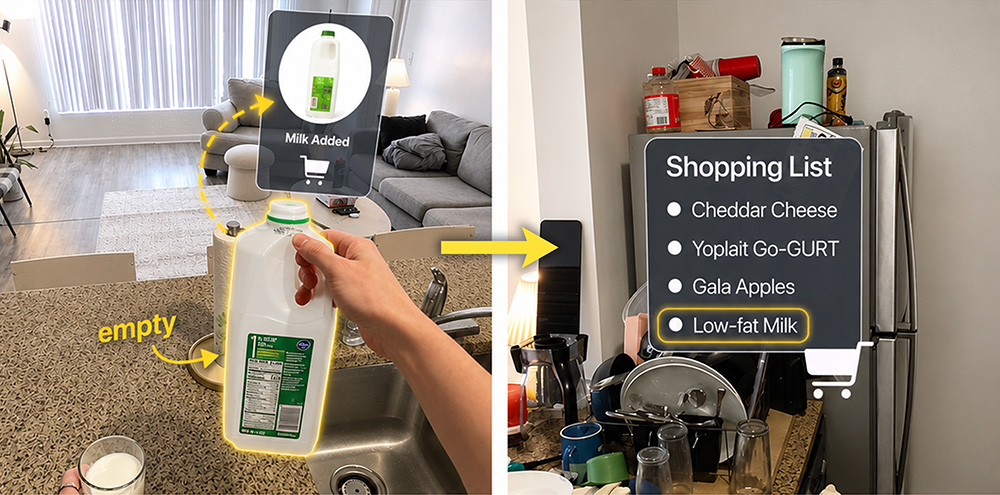}
    \caption{When detecting an empty milk jug, the system infers user intent and automatically adds milk to a shopping list placed strategically on the fridge.}
    \label{fig:p6}
    \vspace{-0.5cm}
\end{figure}

Users of \textit{CalmAR} systems need to maintain agency, remaining in control of the system and their experience. But systems can reduce users' burden to carry out desired actions by automatically suggesting relevant content as soon as the user indicates an intent to perform an action in the system. Systems can anticipate user needs by leveraging behavioral or contextual cues that indicate the most likely relevant virtual elements. By proactively presenting these suggestions upon initial intent, the system minimizes manual searching and navigation, reducing interaction effort while preserving user agency. This approach is exemplified in Figure \ref{fig:p6}: when the user runs out of milk, the system proactively adds it to a shopping list that is automatically placed on the refrigerator.

\subsection{Prioritize a calm environment}

To foster a tranquil user experience, AR interfaces must protect the user's attention from both physical and virtual distractions by mitigating surrounding chaos. Below, we outline strategies to filter out environmental noise and embed calming aesthetics into the UI.

\subsubsection{Soften ``non-calm'' real content. Filter unwanted virtual content}

\begin{figure}[h]
    \centering
    \includegraphics[width=0.95\linewidth]{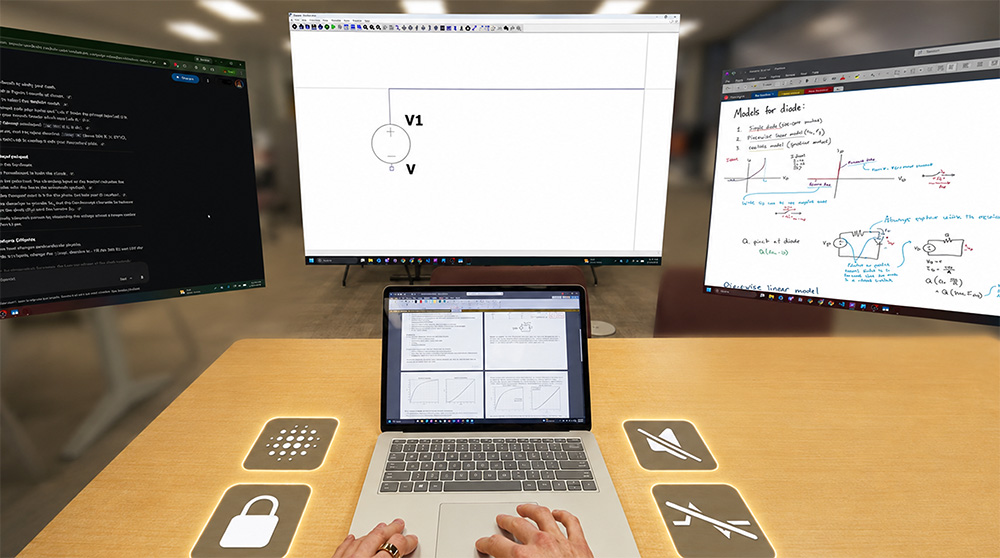}
    \caption{In focus mode, the system blurs the background, enables noise cancellation, and displays world-fixed control icons, softening ``non-calm'' surroundings.}
    \label{fig:p7}
    \vspace{-0.3cm}
\end{figure}

In some cases, content itself, such as real-world advertising or intrusive virtual notifications can reduce the feeling of calmness. Designers should consider softening or diminishing \cite{mann2002diminished} ``non-calm real-world content and filtering out unwanted virtual content. Deploy visual or auditory attenuation techniques to dampen chaotic, noisy, or distracting elements in the user's physical surroundings. Simultaneously, implement content filtering mechanisms to block irrelevant virtual clutter (e.g., ads, non-essential notifications), ensuring that the system prioritizes essential information (where essential is defined based on the context). Figure \ref{fig:p7} depicts this via ``Focus Mode," where the system blurs the world background, turns on noise cancellation, and displays desk-mounted control icons.

\subsubsection{Embed calmness across the entire design process}


Beyond the content presented to users and the high-level properties of the interface, designers should also consider ``calmness'' in all aspects of the experience, including color, typeface, sound, and animation. Prioritize muted color palettes, highly legible and unobtrusive typography, soft auditory cues, and smooth, gentle transitions \cite{rose2014enchanted}. Ensure that every aesthetic and behavioral layer of the interface is intentionally engineered to minimize physiological arousal and maintain a tranquil user state. All prototype figures demonstrate this principle through consistent UI and design choices.

\section{Conclusions and Future Work}

Our exploration of how calm technology principles apply to future intelligent AR systems contributes to a more desirable vision of future AR technology use through a set of preliminary principles and concrete examples of CalmAR design through video prototypes. Future work will instantiate those designs in working, interactive AR systems to better understand and evaluate the effects of CalmAR design on overall user experience. In particular, the principles need empirical validation through evaluation of ecologically valid use cases.



\acknowledgments{The authors acknowledge funding support provided by the Virginia Tech Institute for Creativity, Arts, and Technology. We also thank the students in Meaghan Dee's Advanced Visual Communication Design class for their contributions to the work.}

\bibliographystyle{abbrv-doi}

\bibliography{template}
\end{document}